\documentclass[11pt,a4paper]{article}
\usepackage[T1]{fontenc}
\usepackage{lmodern}
\usepackage{amsmath,amssymb}
\usepackage[margin=25mm,top=23mm,bottom=25mm,footskip=12mm]{geometry}
\usepackage{xcolor}
\definecolor{ink}{HTML}{164C62}
\usepackage[colorlinks=true,citecolor=ink,linkcolor=ink,urlcolor=ink,
  pdfauthor={Yi Zong},pdftitle={Sum-difference entropy and the classical value of repeated GHZ}]{hyperref}
\newcommand{\R}{\mathbb R}
\newcommand{\Z}{\mathbb Z}
\newcommand{\F}{\mathbb F}
\newcommand{\B}{\mathcal B}

\newcommand{\supp}{\operatorname{supp}}
\newcommand{\E}{\mathbb E}
\newcommand{\qed}{\hfill$\square$}
\newcommand{\head}[1]{\par\medskip{\large\bfseries\color{ink}#1}\par\nobreak}
\newcommand{\abs}[1]{\lvert#1\rvert}
\title{Sum-difference entropy and the classical value of repeated GHZ}
\author{Yi Zong}
\date{19 December 2026}
\begin{document}
\begin{center}
{\LARGE\bfseries Sum-difference entropy and the classical\\[3pt]value of repeated GHZ\par}
\vspace{7pt}
{\large Yi Zong}\par
{\small 19 December 2026}
\end{center}
\begin{abstract}
How much information can the difference of two dependent random variables carry if each variable and their sum take at most $2^n$ values? For every $n \ge 2$ we construct a real-valued pair, uniform on its joint support, that can be recovered without error from its difference. The entropy of the difference is at least $n\log_2(2\sqrt{3})-\frac12\log_2 n-7$ bits. This gives the lower bound $\log_2(2\sqrt{3})$ for the Katz-Tao restricted sum-difference exponent. The same construction gives a classical all-win probability of at least $(\sqrt{3}/2)^n/(27\sqrt{3\pi n})$ in $n$ parallel copies of the three-player GHZ game. The common object is a family of integer zero-sum triples in which the parity vector of each entry determines that entry. A shared random linear map enforces this condition at the cost of two hash values. We also give a type-class argument yielding examples with three uniform projections of equal size.
\end{abstract}

\head{1. The information in a difference}
All random variables have finite support. Write $H$ for Shannon entropy in bits
and $H_0(U)=\log_2\abs{\supp U}$. We allow arbitrary dependence between
$X$ and $Y$. The constraint
\[
  \max\{H_0(X),H_0(Y),H_0(X+Y)\}\le n
\]
means that each of three observations admits a separate lossless description
of $n$ bits. How many bits of a uniform message can the fourth observation,
$X-Y$, convey without error? The elementary upper bound is $2n$.

Put $\alpha=\log_2(2\sqrt3)$, $b=\sqrt3/2$ and $c=(27\sqrt{3\pi})^{-1}$.
For the classical three-player GHZ game, let $v_n$ be the largest probability
of winning every coordinate in $n$ independent repetitions. The precise
winning condition is given in Section 2.

\textbf{Theorem 1.} For every integer $n\ge2$ there is a real pair $(X,Y)$,
uniform on its support, satisfying the three constraints above and
\begin{align}
 H(X,Y\mid X-Y)&=0, \nonumber\\
 H(X-Y)=H(X,Y)&\ge n\alpha-\tfrac12\log_2 n+\log_2 c.
 \label{eq:ent}
\end{align}
The same construction gives
\begin{equation}
 v_n\ge c\,n^{-1/2} b^n. \label{eq:game}
\end{equation}
In particular the additive loss in \eqref{eq:ent} is less than
$\tfrac12\log_2 n+7$ bits, since $c>2^{-7}$.

\textbf{Background.}
Katz and Tao \cite{KT} studied restricted sums and differences in connection
with the Kakeya problem. The entropy formulation is due to Ruzsa
\cite[Proposition 1.1]{Lemm}. Lemm used nonuniform weights to obtain a
lower bound above $1.77898$. Further improvements by Georgiev et al.\
\cite{GGSWT} and others are recorded in entry 3b of \cite{table}.
Braverman, Khot and Minzer \cite{GHZ} proved exponential decay for repeated
GHZ. Here the lower bounds for both problems come from the same count.
The finite loss in Theorem 1 refines the estimates of the preliminary
note \cite{prior}.

\newpage
\head{2. Three parity strings and two applications}
Call a family $\mathcal T\subset(\Z^n)^3$ \emph{parity-separated} if
$x+y+z=0$ for every $(x,y,z)\in\mathcal T$ and reduction modulo two
is injective on each of the three coordinate projections of $\mathcal T$.
The three sets of representatives need not agree. Write $N_n$ for the
largest possible size. A triple is determined by its first two parity
strings, so the maximum exists and $1\le N_n\le4^n$. Section 3 proves
\begin{equation}
 N_n\ \ge\ c\,n^{-1/2}(2\sqrt3)^n \qquad(n\ge2).
 \label{eq:count}
\end{equation}

\textbf{Lossless recovery.}
Take a maximizing family. The vector $x-y$ determines $z$ because
\[
  x-y\equiv x+y\equiv z\pmod 2
\]
and the third projection is parity-separated. The sum $x+y=-z$ and
the difference now determine $x$ and $y$ over the integers.
Choose a real linear functional $\ell$ on $\R^n$ injective on the finite
set of differences. Such a choice avoids only finitely many proper
hyperplanes. Apply it to the first two entries of a uniformly sampled
triple and write $X=\ell(x)$, $Y=\ell(y)$. From $X-Y$ one recovers the
triple. In particular the pair and its difference are both uniform on
$N_n$ distinct values. The supports of $X,Y,X+Y=-\ell(z)$ have size at
most $2^n$ each. This proves \eqref{eq:ent} from \eqref{eq:count}.

\textbf{The restricted sum-difference exponent.}
For a nonempty finite $E\subset\R^2$ let $M(E)$ be the maximum of the
cardinalities of its images under $x,y,x+y$. Write $D(E)$ for its image
under $x-y$. The constant $C_{3b}$ is the least $s$ such that
$\abs{D(E)}\le M(E)^s$ for every $E$. Indeed one can take $E$ itself
as the graph on its two projections. Enlarging the vertex sets cannot
decrease the right side for $s\ge0$. Admissible exponents form a closed
set containing $2$ and are at least $1$ by taking $E=\{(0,0),(1,0)\}$.
Taking $E=\supp(X,Y)$ gives $N_n\le2^{nC_{3b}}$, whence
\begin{equation}
  C_{3b}\ge \alpha=1.792481250360578\ldots . \label{eq:KT}
\end{equation}

\textbf{The GHZ strategy.}
The questions are $u,v,u\oplus v$ for independent uniform $n$-bit strings
$u,v$. Each player returns an $n$-bit string using only their own question.
They win if the XOR of the three responses equals $u\lor v$ bitwise.
Each player looks up the vector with their parity in the corresponding
projection, returning its high bit modulo four coordinatewise. Missing
questions receive arbitrary answers.

For any triple, write a coordinate as $x_i\equiv u_i+2a_i\pmod4$ and
similarly for the other two. The third low bit is $u_i\oplus v_i$.
The three low bits sum to twice $u_i\lor v_i$. The zero-sum condition
modulo four forces the three high bits to have exactly this OR as their XOR.
Distinct triples win distinct ordered question pairs. Thus $4^n v_n\ge N_n$,
which gives \eqref{eq:game}. As $v_n>0$ and concatenation gives
$v_{m+n}\ge v_m v_n$, Fekete's lemma yields
\begin{equation}
  \rho:=\lim_{n\to\infty}v_n^{1/n}\ge\sqrt3/2. \label{eq:rho}
\end{equation}

The two applications use different parts of the integer structure.
Recovering $x$ from $2x$ in the difference argument uses the absence
of $2$-torsion. In the game, only the residues modulo four enter.
This is why we keep integer representatives until the final step.
\newpage
\head{3. The counting bound}
\textbf{Lemma 2 (a common hash).}
Let $B\subset\Z^n$ be finite and nonempty. Let $T$ count the ordered
zero-sum triples in $B^3$, and let $K$ be the largest number of vectors
in $B$ of any one parity. If reduction modulo a prime $p$ is injective on
$B$, then
\begin{equation}
 N_n\ge\frac{T}{p^2}\left(1+\frac{K-1}{p}\right)^{-3}.
 \label{eq:hash}
\end{equation}

\textit{Proof.}
Choose $r$ uniformly in $\F_p^n$ and set $h(x)=r\cdot x\bmod p$.
For each position separately and each nonempty class defined by a parity
and a hash value, select one vector uniformly. Make these selections
independently given $r$, including when two positions use the same class.

Fix a triple. Write $i,j,k$ for the three class sizes containing its entries.
The conditional survival probability is $1/(ijk)$. Each distinct vector
with the same parity as $x$ has probability $1/p$ of hashing to $h(x)$.
Consequently $\E(i+j+k)\le3(1+(K-1)/p)$. By AM--GM and convexity,
\[
 \E\frac1{ijk}\ \ge\ \E\left[\left(\frac3{i+j+k}\right)^3\right]
       \ \ge\ \left(\frac3{\E(i+j+k)}\right)^3.
\]
This uses no independence of the class sizes. Fix a realization with at
least the expected number of survivors. Partition them by $(h(x),h(y))$.
Since $h(z)=-h(x)-h(y)$, all three hashes are fixed within each part.
The largest part is parity-separated and proves \eqref{eq:hash}. \qed

\textbf{Lattice points.}
Write $\B_n$ for the unit Euclidean ball and $\omega_n$ for its volume.
Let $P_n$ be the probability that the sum of two independent uniform
points of $\B_n$ lies in $\B_n$. Fix $n\ge2$ and take
\[
 R=2(2p/\omega_n)^{1/n},\qquad B=\Z^n\cap R\B_n,\qquad
 \delta=\sqrt n/R.
\]
For large primes $p$, $2R<p$ and $\delta<1$. Cubes of side two centred
at the lattice points of one parity have disjoint interiors and lie in
$(R+\sqrt n)\B_n$. Also, if $x,y,x+y$ lie in $(R-\sqrt n)\B_n$,
rounding $x,y$ to the nearest lattice points changes each by at most
$\sqrt n/2$ and their sum by at most $\sqrt n$. The preimage of any
integer pair has volume at most one. Thus
\[
 K\le 2p(1+\delta)^n,\qquad
 T\ge P_n\omega_n^2(R-\sqrt n)^{2n}
     =4^n\,4p^2P_n(1-\delta)^{2n}.
\]
Let $p\to\infty$ in \eqref{eq:hash} with $n$ fixed to obtain
\begin{equation}
 N_n\ge \frac4{27}\,4^n P_n. \label{eq:ball}
\end{equation}
No estimate on the lattice error uniform in $n$ is needed.

\textbf{Choice of scale.}
More generally, if $\omega_n(R/2)^n=\lambda p$ with $\lambda>0$
fixed, the bounds on $K$ and $T$ become $\lambda p(1+\delta)^n$
and $4^n\lambda^2p^2P_n(1-\delta)^{2n}$, respectively. The surviving
factor in front of $4^nP_n$ is then
\[
 f(\lambda)=\lambda^2/(1+\lambda)^3,\qquad
 f'(\lambda)=\lambda(2-\lambda)/(1+\lambda)^4.
\]
The choice $\lambda=2$ maximizes this lower estimate. We do not need
the ball to be extremal among all shapes.

\newpage
\head{4. The finite entropy loss}
For a fixed first point $x\in\B_n$, the permitted second points form the
intersection of two unit balls with centres at distance $\|x\|\le1$.
This lens consists of two congruent caps. Their cutting planes are at
distance $\|x\|/2$ from the respective centres. Slicing perpendicular to
the line of centres gives, with $s=(n-1)/2$,
\begin{equation}
 P_n\ge\frac{\int_{1/2}^1(1-t^2)^s\,dt}
                {\int_0^1(1-t^2)^s\,dt}. \label{eq:caps}
\end{equation}
The denominator is at most
$\int_0^\infty e^{-s t^2}\,dt=\sqrt{\pi/(2(n-1))}\le\sqrt{\pi/n}$.
For the numerator use the interval $[1/2,1/2+1/(4n)]$. Throughout it,
\[
 1-t^2\ \ge\
 \frac34\left(1-\frac1{3n}-\frac1{12n^2}\right)
 \ \ge\ \frac34\left(1-\frac1{2n}\right).
\]
Bernoulli's inequality gives $(1-1/(2n))^s\ge(1-1/(2n))^n\ge1/2$.
Hence $P_n\ge b^{n-1}/(8\sqrt{\pi n})$. Substitution in
\eqref{eq:ball} gives
\[
 N_n\ge \frac{(2\sqrt3)^n}{27\sqrt{3\pi n}},
\]
as required in \eqref{eq:count}. This completes the proof of Theorem 1.
\qed

For example, at $n=4096$ the integer comparison $12^{2048}>2^{7342}$
and $c>2^{-7}$ give $N_{4096}>2^{7329}$.
This dimension alone gives $C_{3b}>7329/4096=1.789306640625$.

\head{5. Uniform projections}
There is an additional simplification if only the limiting entropy
ratio matters. We give the details because uniformity on the set of
pairs need not imply uniformity on a coordinate projection.

\textbf{Proposition 3.}
The supremum of
\begin{equation}
 \frac{H(X-Y)}{\max\{H(X),H(Y),H(X+Y)\}} \label{eq:ratio}
\end{equation}
over finitely supported real pairs with positive denominator is $C_{3b}$.
The supremum is unchanged if one requires that the pair be uniform on
its support, that its difference recover it without error, and that
$X,Y,X+Y$ each be uniform on their respective supports.
For every $\eta>0$ there are such pairs with ratio at least $\alpha-\eta$
for which all three support sizes are equal.

\textit{Proof.}
For the upper bound we recall the type-class argument
\cite{Ruzsa,Lemm,GR}. For a rational joint law and a common multiple
$m$ of its denominators, take all sequences of $m$ pairs with this
empirical law. Each of the four projections has image exactly the type
class of its induced law. Indeed, simultaneous permutations of positions
produce every sequence of each projected type. A single linear functional
on $\R^m$ can be chosen injective on all four finite images, so the defining
inequality for $C_{3b}$ applies to their cardinalities. For any fixed
projected law $Q$ the log cardinality is
\[
 \log_2\frac{m!}{\prod_a(mQ(a))!}=mH(Q)+O_Q(\log m).
\]
Dividing by $m$ and taking the limit proves the upper bound. Approximation
on a fixed finite support gives it for arbitrary probabilities.

\newpage
For the reverse inequality, start with any $E$ with at least two distinct
differences. Retain a single pair per difference and put the uniform law on
these pairs. In the joint type class of length $m$ the difference sequence
still determines the pair sequence. Its uniform law projects to uniform
laws on the three other type classes by transitivity of coordinate
permutations. Choose a common linear functional as above. The ratio
\eqref{eq:ratio} tends, along multiples of $\abs{D(E)}$, to at least
$\log_2\abs{D(E)}/\log_2 M(E)$, since the original three projected entropies
are at most $\log_2 M(E)$. Taking the supremum over $E$ proves the first
assertion.

\textbf{Equal support sizes.}
Take a parity-separated family of size $N_n>1$. Each of the three
differences $x-y$, $y-z$ and $z-x$ separately determines the triple,
by the parity argument in Section 2 applied cyclically. Let $\mathcal U$
be the type class of the uniform law on the triples, for a length $m$
divisible by $N_n$. Write $U,V,W$ for the three rows of a uniformly
sampled element of $\mathcal U$. Each row is uniform on its type class,
of cardinality at most $2^{mn}$.

Take three independent copies, rotating the roles of the rows, and set
\[
 X'=(U_1,V_2,W_3),\qquad Y'=(V_1,W_2,U_3),\qquad
 Z'=(W_1,U_2,V_3).
\]
The rows sum to zero and have uniform distributions on supports of the
same size $M\le2^{3mn}$. Each pairwise difference recovers all three
copies. Project all rows by one real linear functional that separates
the finitely many row values and differences. The resulting variables
$X,Y,Z$ retain these properties, and $X+Y=-Z$. In particular
\[
 \frac{H(X-Y)}{\log_2 M}
 =\frac{3\log_2\abs{\mathcal U}}{\log_2 M}
 \ge\frac{3m\log_2 N_n-O_n(\log m)}{3mn}.
\]
First choose $n$ large using \eqref{eq:count}, then $m$ large at that
fixed $n$. \qed

\textbf{Verification and disclosure.}
An earlier note and the Lean 4 project were released under the author's
handle \texttt{singletaps} \cite{prior}. The Lean statements
\texttt{Review.real\_sum\_difference} and \texttt{Review.classical\_ghz}
prove \eqref{eq:KT} and \eqref{eq:rho} by tensor powers and finite Gaussian
sums. The ball argument, the finite constants here and Proposition 3 are
paper proofs. OpenAI models and Codex were used extensively for discovery,
proof development, formalization, computational checks and writing.

\begingroup
\footnotesize
\renewcommand{\refname}{References}

\endgroup
\end{document}